\documentclass[runningheads]{llncs}
\usepackage[T1]{fontenc}
\usepackage{graphicx}
\usepackage{amsmath,amssymb}
\usepackage{booktabs}
\usepackage{float}
\usepackage{url}
\usepackage{cite}

\begin{document}

\title{Secure Offloading in UAV Relay-Aided IoT Networks with Backscatter Communication and NOMA}
\titlerunning{Secure Offloading in UAV Relay-Aided IoT Networks with BC-NOMA}

\author{Ngoc-Anh Bui\inst{1,3}\orcidID{0000-0001-6703-3868} \and
Anh-Nhat Nguyen\inst{2}\orcidID{0009-0009-4006-4352} \and
Quyet-Thang Huynh\inst{3}\orcidID{0000-0002-0788-6380}}
\authorrunning{N.-A. Bui et al.}

\institute{ICT Department, FPT University, Vietnam\\
\email{anhbn5@fe.edu.vn}
\and Faculty of Information Assurance, FPT University, Vietnam\\
\email{nhatna3@fe.edu.vn}
\and School of Information and Communication Technology,\\ Hanoi University of Science and Technology, Vietnam\\
\email{thang.huynhquyet@hust.edu.vn}}

\maketitle

\begin{abstract}
This study analyzes secure task offloading in an unmanned aerial vehicle (UAV)-aided backscatter communication network in the presence of a passive eavesdropper. The UAV serves both as an airborne decode-and-forward relay and as a radio-frequency carrier source that enables backscatter edge devices to transmit tasks using uplink non-orthogonal multiple access (NOMA). We formulate secrecy successful computation probability (SSCP) using dimensionally consistent latency and securely delivered-bit constraints. For symmetric Nakagami-$m$ fading channels, we derive a tractable finite-sum approximation of SSCP using Gaussian--Chebyshev quadrature. Monte Carlo simulations validate the analysis. A refined grid search over the NOMA power-allocation and task-partition coefficients identifies interior operating points that jointly balance both devices' latency-secrecy requirements ($\rho^\star\approx0.775$--$0.90$ for the tested powers and $\alpha^\star\approx0.70$--$0.90$ for the tested workloads), well away from the degenerate boundaries where one device's share collapses.

\end{abstract}

\section{Introduction}

Mobile edge computing (MEC) enables resource-constrained Internet of Things (IoT) devices to execute computation-intensive and latency-sensitive tasks at nearby edge servers \cite{mao2017survey,mach2017survey,sardellitti2015joint,you2017energy}. Wireless-powered and energy-harvesting MEC further extend service availability for low-power devices, but active radio transmission can still dominate their energy consumption \cite{mao2016dynamic,bi2018computation}. UAVs provide flexible coverage and favorable air-to-ground propagation, making them attractive as relays, aerial access points, and mobile edge platforms \cite{alhourani2014optimal,zeng2016wireless,jeong2018mobile,zhou2018computation,zeng2019accessing}.

NOMA allows multiple devices to share time-frequency resources through power-domain multiplexing and successive interference cancellation (SIC) \cite{islam2017power,ding2017survey}. Its integration with MEC can reduce offloading energy or completion time through joint communication-computation resource allocation \cite{kiani2018edge,ding2019joint,fang2020optimal,ding2022hybrid,chen2024computation}. In parallel, ambient backscatter communication (BC) enables passive or ultra-low-power devices to transmit by reflecting incident radio-frequency signals \cite{liu2013ambient,huynh2018ambient,lu2018ambient,long2020symbiotic}. Backscatter-assisted MEC has consequently emerged as an energy-efficient offloading mechanism \cite{nguyen2021backscatter}.

The use of UAVs as carrier sources or mobile readers further expands the operating region of backscatter systems. Han et al. studied performance and trajectory optimization in UAV-aided backscatter communications \cite{han2021uav}. The present authors subsequently investigated UAV-assisted MEC architectures combining BC and NOMA \cite{nguyen2026bc}. However, wireless broadcast transmission is vulnerable to passive eavesdropping. Physical-layer security provides information-theoretic mechanisms for protecting wireless links without imposing complex cryptography on low-power tags \cite{wyner1975wiretap,bloch2008wireless,saad2014physical}. Recent studies have analyzed secure ambient backscatter under mobility and imperfect channel estimation \cite{muratkar2022physical}, UAV-assisted ambient backscatter with cooperative jamming \cite{jia2024secrecy}, and RIS-assisted secure backscatter \cite{pei2024secrecy}.

Existing studies therefore address UAV-enabled MEC, NOMA offloading, backscatter-assisted computing, and secure backscatter, but do not fully characterize the joint latency-and-secrecy success event for two-device BC-NOMA task offloading through a UAV decode-and-forward relay. In particular, our own prior study \cite{nguyen2026bc} combines UAV relaying, BC, NOMA, and MEC but evaluates only task-completion latency, without an eavesdropper or a secrecy metric. Relative to \cite{nguyen2026bc} and the closest studies from the authors' line \cite{nguyen2024relay,nguyen2024secrecyrelay,nguyen2024imperfect,nguyen2025friendly,nguyen2026multiantenna,nguyen2026energy}, as well as non-affiliated work on secure UAV-NOMA relaying and RIS-assisted backscatter \cite{jia2024secrecy,pei2024secrecy,muratkar2022physical}, this paper differs in three concrete ways: (i) it introduces the joint event $E_i^{(0)}$ in \eqref{eq:sscp}, requiring a task to be both latency- and secrecy-feasible at once, rather than treating the two as separate metrics; (ii) it removes a dimensional inconsistency between the secrecy-bit and rate constraints by expressing both sides of \eqref{eq:secrecybits}--\eqref{eq:thresholds} in the same units; and (iii) it applies the SSCP event to the two-device carrier-sharing structure in which $X_H,X_L,Y_H,Y_L$ enter the joint probability through one shared UAV carrier and one forwarding hop, addressed by the triple Gauss--Chebyshev derivation in Appendix~\ref{app:proof}. A numerical comparison against the non-affiliated designs is left for future work. This paper makes two contributions:
\begin{itemize}
  \item It formulates a dimensionally consistent end-to-end SSCP event that jointly requires successful two-hop offloading within the latency budget and enough securely delivered bits for both backscatter NOMA devices.
  \item It derives a Gaussian--Chebyshev quadrature-based finite-sum approximation for SSCP under product Nakagami-$m$ backscatter channels and validates the approximation through Monte Carlo simulation across key system parameters.
\end{itemize}

The remainder of the paper is organized as follows. Section~\ref{sec:model} presents the system model and communication protocol. Section~\ref{sec:sscp} formulates and analyzes SSCP. Section~\ref{sec:numerical} reports numerical results. Section~\ref{sec:conclusion} concludes the paper.

\section{Network Model}\label{sec:model}
\subsection{System Model}

\begin{figure}[t]
\centering
\includegraphics[width=.72\textwidth]{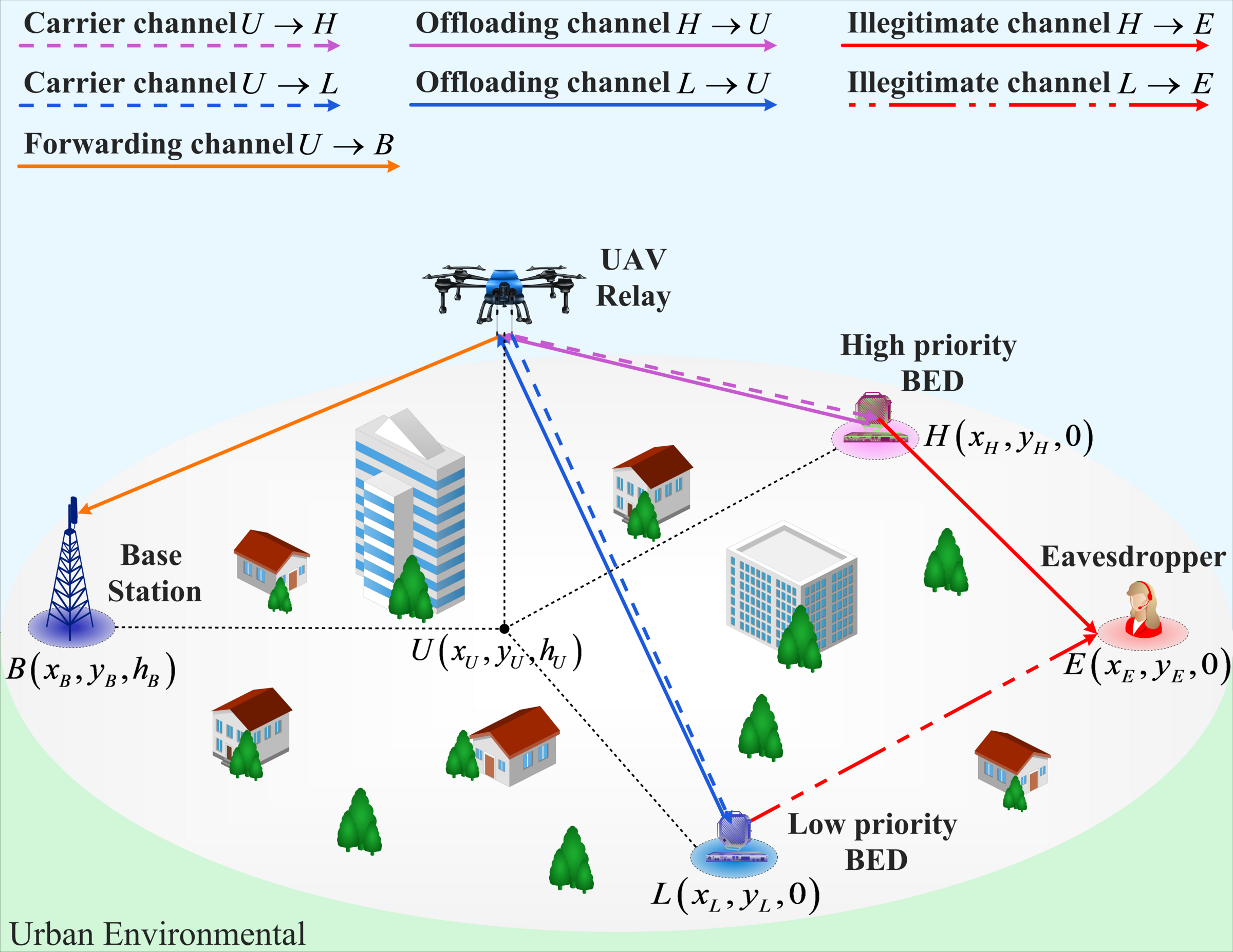}
\caption{UAV relay-aided BC-NOMA MEC system model.}\label{fig:system}
\end{figure}

Figure~\ref{fig:system} shows an urban IoT network supported by a BC-NOMA UAV relay. Two backscatter edge devices (BEDs), a high-priority device $H(x_H,y_H,0)$ and a low-priority device $L(x_L,y_L,0)$, offload computation tasks to an MEC server located at base station $B(x_B,y_B,h_B)$. A UAV $U(x_U,y_U,h_U)$ operates as a decode-and-forward relay and supplies the carrier signal used by the BEDs. A passive eavesdropper $E(x_E,y_E,0)$ attempts to decode the backscattered signals.

\emph{Scope of the threat and channel model:} eavesdropping is modeled only on the BED-to-UAV hop; $E$ is not assumed to overhear the conventional point-to-point UAV-to-BS hop, whose secrecy is left to future work. Residual self-interference at the UAV between its emitted carrier and the backscattered return is assumed negligible relative to $N_U$. The forward ($h_{iU}^{c}$) and reverse ($h_{iU}^{b}$) legs of each monostatic link are independent small-scale fading draws sharing one round-trip path loss $\ell_{iU}$, as is standard for monostatic backscatter channels. $E$ is assumed to lack SIC and to decode each BED's symbol treating the other's as noise -- the conservative, $E$-favorable choice. The power-split $\rho$ divides the single UAV carrier between $H$ and $L$ only in the power domain; both BEDs share the same time-frequency resource and are separated by SIC at the UAV and by treating-as-noise decoding at $E$.

For an air-to-ground link $\Phi\in\{HU,LU,UB\}$, the average path loss follows the probabilistic LoS/NLoS model \cite{alhourani2014optimal,zeng2019accessing}:
\begin{equation}
\ell_{\Phi}=\left[\kappa_{\mathrm{NLoS}}+
\frac{\kappa_{\mathrm{LoS}}-\kappa_{\mathrm{NLoS}}}
{1+\nu\exp\!\left(-\upsilon\left(\frac{180}{\pi}\theta_{\Phi}-\nu\right)\right)}\right]d_{\Phi}^{\sigma},
\label{eq:pathloss}
\end{equation}
where $\theta_{\Phi}=\arcsin(h_U/d_{\Phi})$ is the elevation angle, $d_{\Phi}=\sqrt{x_{\Phi}^{2}+y_{\Phi}^{2}+h_{\Phi}^{2}}$, $\sigma$ is the path-loss exponent, and $\kappa_{\mathrm{LoS}}$ and $\kappa_{\mathrm{NLoS}}$ are dimensionless propagation-loss factors. In the normalized numerical model they are specified directly, rather than reconstructed from a carrier frequency or another dimensional reference quantity.

Let $h_{iU}^{c}$ and $h_{iU}^{b}$ denote the carrier and backscatter links for $i\in\{H,L\}$, $h_{iE}^{b}$ the BED-to-eavesdropper link, and $h_{UB}$ the UAV-to-BS link. All links follow Nakagami-$m$ fading. For a generic channel gain $|h_{\Theta}|^2$ with mean $\Omega_{\Theta}$ and integer shape $m_{\Theta}$,
\begin{align}
F_{|h_{\Theta}|^2}(y)&=1-e^{-m_{\Theta}y/\Omega_{\Theta}}
\sum_{s=0}^{m_{\Theta}-1}\frac{1}{s!}
\left(\frac{m_{\Theta}y}{\Omega_{\Theta}}\right)^s,\\
f_{|h_{\Theta}|^2}(y)&=\frac{(m_{\Theta}/\Omega_{\Theta})^{m_{\Theta}}}{\Gamma(m_{\Theta})}
y^{m_{\Theta}-1}e^{-m_{\Theta}y/\Omega_{\Theta}}.
\label{eq:nakagami-cdf-pdf}
\end{align}

Define the cascaded gains $X_i=|h_{iU}^{c}|^2|h_{iU}^{b}|^2$ and $Y_i=|h_{iU}^{c}|^2|h_{iE}^{b}|^2$. Their CDF and PDF can be expressed through the modified Bessel function of the second kind \cite{gradshteyn2014table}:
\begin{align}
F_{\psi_i}(x)&=1-\Phi_{1,i}\sum_{s=0}^{m_{ci}-1}\Phi_i^{(s)}
x^{(m_{bi}+s)/2}K_{m_{bi}-s}(\vartheta_i\sqrt{x}),
\label{eq:cascaded-cdf}\\
f_{\psi_i}(x)&=-\Phi_{1,i}\sum_{s=0}^{m_{ci}-1}\Phi_i^{(s)}\sqrt{x}^{m_{bi}+s-2}
\left[\sqrt{x}\,K_{m_{bi}-s}(\vartheta_i\sqrt{x})\right.\nonumber\\
&\hspace{24mm}\left.-\Phi_{2,i}^{(s)}x\vartheta_i
\bigl(K_{m_{bi}-s-1}(\vartheta_i\sqrt{x})+K_{m_{bi}-s+1}(\vartheta_i\sqrt{x})\bigr)\right],
\label{eq:cascaded-pdf}
\end{align}
where $\vartheta_i=2\sqrt{m_{ci}m_{bi}/(\Omega_{ci}\Omega_{bi})}$ denotes the Bessel-scale parameter, distinct from the elevation angle $\theta_\Phi$ above and from the latency--secrecy threshold $\theta_i$ introduced in \eqref{eq:thresholds}, and the coefficients $\Phi_{1,i}$, $\Phi_i^{(s)}$, and $\Phi_{2,i}^{(s)}$ collect the Nakagami parameters. Since the carrier and backscatter legs of a BED-to-UAV link traverse the same physical path in opposite directions, we assume $\ell_{iU}^{c}=\ell_{iU}^{b}=\ell_{iU}$ (a single round-trip path loss per device); the two channel coefficients $h_{iU}^{c},h_{iU}^{b}$ remain independent small-scale fading draws. We further adopt a common receiver noise power across the UAV, base station, and eavesdropper, so that $\gamma_0=P_U/N_U$ is reused in place of separately defined $\gamma_3=P_U/N_E$ and $\gamma_6=P_U/N_B$ terms.

\subsection{Communication Protocol}

\begin{figure}[t]
\centering
\includegraphics[width=.88\textwidth]{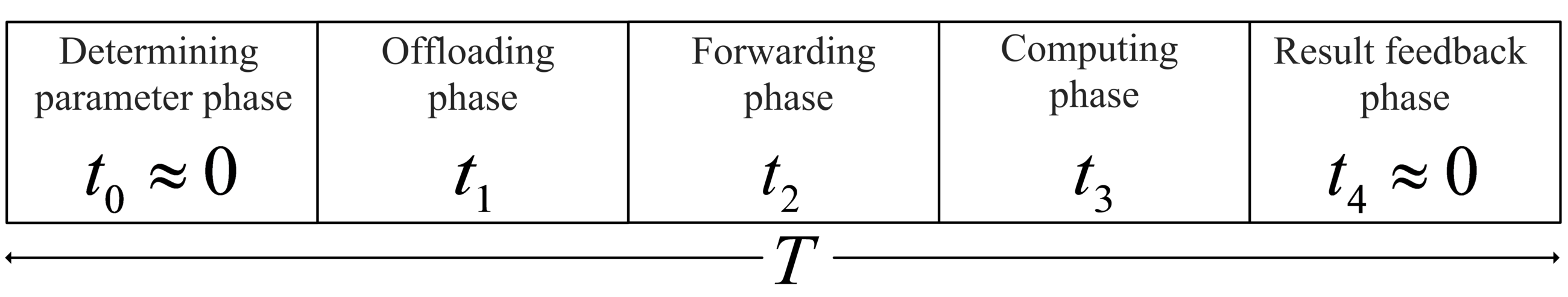}
\caption{Communication-protocol timeline.}\label{fig:timeline}
\end{figure}

The protocol in Fig.~\ref{fig:timeline} contains channel acquisition, offloading, forwarding, edge computation, and result feedback. Pilot signaling and feedback are assumed negligible relative to the offloading and computing intervals.

The phase markers $t_0,\ldots,t_4$ in Fig.~\ref{fig:timeline} are figure-only labels; the corresponding analytical durations below are written $\tau_{\mathrm{comp}}$ and $\tau_i^{\mathrm{off}}$.

During the offloading interval, the UAV emits an unmodulated carrier while the BEDs transmit using uplink NOMA. The signal at the UAV is
\begin{equation}
y_U=\sqrt{\frac{\rho\beta_H P_U}{\ell_{HU}^{c}\ell_{HU}^{b}}}\,h_{HU}^{c}h_{HU}^{b}c_Hs_H
+\sqrt{\frac{(1-\rho)\beta_L P_U}{\ell_{LU}^{c}\ell_{LU}^{b}}}\,h_{LU}^{c}h_{LU}^{b}c_Ls_L+n_U.
\end{equation}
Here $P_U$ is the UAV transmit power, $\rho\in(0.5,1]$ is the NOMA power-allocation coefficient assigned to $H$ (and $1-\rho$ to $L$), $\beta_i$ is the backscatter coefficient, $s_H,s_L$ are the unit-energy data symbols, and $n_U\sim\mathcal{CN}(0,N_U)$. With perfect SIC and $H$ decoded first,
\begin{equation}
\gamma_H^U=\frac{\gamma_1X_H}{\gamma_2X_L+1},\qquad
\gamma_L^U=\gamma_2X_L,
\end{equation}
where $\gamma_0=P_U/N_U$, $\gamma_1=\rho\beta_H\gamma_0/(\ell_{HU}^{c}\ell_{HU}^{b})$, and $\gamma_2=(1-\rho)\beta_L\gamma_0/(\ell_{LU}^{c}\ell_{LU}^{b})$.

The eavesdropper receives
\begin{equation}
y_E=\sqrt{\frac{\rho\beta_HP_U}{\ell_{HU}^{c}d_{HE}^{\sigma}}}\,h_{HU}^{c}h_{HE}^{b}c_Hs_H
+\sqrt{\frac{(1-\rho)\beta_LP_U}{\ell_{LU}^{c}d_{LE}^{\sigma}}}\,h_{LU}^{c}h_{LE}^{b}c_Ls_L+n_E,
\end{equation}
with corresponding SINRs
\begin{equation}
\gamma_H^E=\frac{\gamma_4Y_H}{\gamma_5Y_L+1},\qquad
\gamma_L^E=\gamma_5Y_L.
\end{equation}

During forwarding, the UAV transmits the decoded tasks to the BS:
\begin{equation}
y_B=\sqrt{\frac{P_U}{\ell_{UB}}}\left(\sqrt{\rho}s_H+\sqrt{1-\rho}s_L\right)h_{UB}+n_B.
\end{equation}
Let $Z=|h_{UB}|^2$. The BS-side SINRs are
\begin{equation}
\gamma_H^B=\frac{\gamma_7Z}{\gamma_8Z+1},\qquad \gamma_L^B=\gamma_8Z,
\label{eq:sinr-bs}
\end{equation}
where $\gamma_6=P_U/N_B$, $\gamma_7=\rho\gamma_6/\ell_{UB}$, and $\gamma_8=(1-\rho)\gamma_6/\ell_{UB}$.

The baseline model partitions an aggregate offloaded workload of $l$ bits between the two devices: $L_H^{\mathrm{off}}=\alpha l$ and $L_L^{\mathrm{off}}=(1-\alpha)l$, where $0<\alpha<1$ is the \emph{task-partition coefficient}. It is not a local-versus-edge offloading ratio; modeling such a ratio would additionally require local-computation latency and energy. The MEC computing time is
\begin{equation}
\tau_{\mathrm{comp}}=\frac{\mu\sum_{i\in\{H,L\}}L_i^{\mathrm{off}}}{f_B^{\mathrm{MEC}}},
\end{equation}
where $\mu$ is the required number of CPU cycles per bit and $f_B^{\mathrm{MEC}}$ is the CPU frequency of the MEC server hosted at $B$. The two communication hops share the remaining interval $T_{\mathrm{blk}}-\tau_{\mathrm{comp}}$ equally, where $T_{\mathrm{blk}}$ is the fixed transmission-block duration.

\section{Secrecy Successful Computation Analysis}\label{sec:sscp}
\subsection{Secrecy Service and End-to-End Offloading}

The secrecy service, measured in securely delivered bits during the BED-to-UAV interval, is
\begin{equation}
B_i^{\mathrm{sec}}=\frac{T_{\mathrm{blk}}-\tau_{\mathrm{comp}}}{2}W
\left[\log_2(1+\gamma_i^U)-\log_2(1+\gamma_i^E)\right]^+,
\label{eq:secrecybits}
\end{equation}
For the two-hop decode-and-forward path, $\gamma_i^{\mathrm{e2e}}=\min\{\gamma_i^U,\gamma_i^B\}$. The communication time required for $L_i^{\mathrm{off}}$ bits is
\begin{equation}
\tau_i^{\mathrm{off}}=\frac{2L_i^{\mathrm{off}}}{W\log_2(1+\gamma_i^{\mathrm{e2e}})},\qquad
\tau_{\mathrm{sys}}=\max\{\tau_H^{\mathrm{off}},\tau_L^{\mathrm{off}}\}.
\end{equation}

\subsection{SSCP Formulation}

Let $T^{\mathrm{th}}=T_{\mathrm{blk}}-\tau_{\mathrm{comp}}$. Define the per-device success event $E_i^{(0)}=E_i^{\mathrm{dec}}\cap E_i^{\mathrm{sec}}\cap E_i^{\mathrm{ddl}}$, where $E_i^{\mathrm{dec}}$ is correct decoding of device $i$'s stream at the UAV and BS, $E_i^{\mathrm{sec}}=\{B_i^{\mathrm{sec}}\ge L_i^{\mathrm{off}}\}$ compares securely delivered bits with required offloaded bits, and the deadline event $E_i^{\mathrm{ddl}}=\{\tau_{\mathrm{sys}}\le T^{\mathrm{th}}\}$ is shared rather than per-device, since both streams draw on the same block through $\tau_{\mathrm{sys}}=\max\{\tau_H^{\mathrm{off}},\tau_L^{\mathrm{off}}\}$. Under perfect SIC, device $i$ decodes correctly at both hops exactly when $\tau_i^{\mathrm{off}}\le T^{\mathrm{th}}$, the same condition aggregated into $\tau_{\mathrm{sys}}\le T^{\mathrm{th}}$; hence $E_i^{\mathrm{dec}}\supseteq E_i^{\mathrm{ddl}}$, and $E_i^{\mathrm{dec}}$ adds no independent term to \eqref{eq:sscp} below. The SSCP is
\begin{equation}
\Psi=\Psi_{\mathrm{sys}}^{(0)}=\Pr\Big\{\bigcap_{i\in\{H,L\}}E_i^{(0)}\Big\}
=\Pr\left\{\tau_{\mathrm{sys}}\le T^{\mathrm{th}},\;
B_H^{\mathrm{sec}}\ge L_H^{\mathrm{off}},\;
B_L^{\mathrm{sec}}\ge L_L^{\mathrm{off}}\right\},
\label{eq:sscp}
\end{equation}
with the deadline event coupled across $i$ rather than factored, because $\tau_{\mathrm{sys}}$ mixes both devices' communication times.

Define separate latency and secrecy thresholds
\begin{equation}
\theta_i^{\mathrm{lat}}=2^{\frac{2L_i^{\mathrm{off}}}{T^{\mathrm{th}}W}}-1,
\qquad
\phi_i^{\mathrm{sec}}=2^{\frac{2L_i^{\mathrm{off}}}{T^{\mathrm{th}}W}},
\label{eq:thresholds}
\end{equation}
The deadline inequality gives $\gamma_i^{\mathrm{e2e}}\ge\theta_i^{\mathrm{lat}}$, whereas the secrecy inequality gives $(1+\gamma_i^U)/(1+\gamma_i^E)\ge\phi_i^{\mathrm{sec}}$. These thresholds have different semantic roles even though the equal two-phase allocation implies $\phi_i^{\mathrm{sec}}=1+\theta_i^{\mathrm{lat}}$ in the baseline protocol. Both exponents contain one, not two, factors of $T^{\mathrm{th}}$, and all quantities in each comparison have consistent units.

\begin{remark}[Independence approximation]\label{rem:independence}
The derivation below treats the four cascaded gains $X_H,X_L,Y_H,Y_L$ as mutually independent conditional on the UAV position.
\end{remark}

\begin{theorem}[SSCP under model $M0$]
For integer $m$ under the symmetric cascaded-fading specialization $m_{ci}=m_{bi}=m$ and $\Omega_{ci}=\Omega_{bi}=\Omega$ for $i\in\{H,L\}$, and under the independence approximation above, the SSCP in \eqref{eq:sscp} admits the following Gaussian--Chebyshev finite-sum approximation:
\begin{align}
\Psi \approx {}&\frac{\pi^3[1-F_Z(\Xi_1)]}{8OPQ}
\sum_{o=1}^{O}\sum_{p=1}^{P}\sum_{q=1}^{Q}
\sqrt{1-\omega_o^2}\sqrt{1-\omega_p^2}\sqrt{1-\omega_q^2}\nonumber\\
&\times\frac{\Xi_4^{(\kappa_o)}e^{-\Xi_2-\Xi_3^{(\kappa_o)}}}
{\xi_o\xi_p^{(\kappa_o)}}
F_{Y_H}\!\left(\Xi_5^{(\kappa_o,\kappa_p,\xi_q^{(\kappa_o)})}\right)
f_{Y_L}\!\left(\xi_q^{(\kappa_o)}\right)f_{X_H}(\kappa_p)f_{X_L}(\kappa_o),
\label{eq:theorem}
\end{align}
where $\omega_j=\cos\!\left(\dfrac{\pi(2j-1)}{2J}\right)$ for $J\in\{O,P,Q\}$, and the quadrature nodes are
\begin{align}
\xi_o&=\frac{(\omega_o+1)e^{-\Xi_2}}{2}, &
\kappa_o&=-\ln\xi_o, &
\xi_p^{(\kappa_o)}&=\frac{(\omega_p+1)e^{-\Xi_3^{(\kappa_o)}}}{2},\label{eq:nodes}\\
\kappa_p&=-\ln\xi_p^{(\kappa_o)}, &
\xi_q^{(\kappa_o)}&=\frac{(\omega_q+1)\Xi_4^{(\kappa_o)}}{2}. & &\nonumber
\end{align}
The integration limits $\Xi_1,\ldots,\Xi_5$ are
\begin{align}
\Xi_1&=\max\left\{\frac{\theta_H^{\mathrm{lat}}}{\gamma_7-\theta_H^{\mathrm{lat}}\gamma_8},
\frac{\theta_L^{\mathrm{lat}}}{\gamma_8}\right\},\label{eq:limits}\\
\Xi_2&=\max\left\{\frac{\theta_L^{\mathrm{lat}}}{\gamma_2},
\frac{\phi_L^{\mathrm{sec}}-1}{\gamma_2}\right\},\\
\Xi_3^{(\kappa_o)}&=\max\left\{
\frac{\theta_H^{\mathrm{lat}}(\gamma_2\kappa_o+1)}{\gamma_1},
\frac{(\phi_H^{\mathrm{sec}}-1)(\gamma_2\kappa_o+1)}{\gamma_1}\right\},\\
\Xi_4^{(\kappa_o)}&=\frac{\gamma_2\kappa_o-\phi_L^{\mathrm{sec}}+1}
{\gamma_5\phi_L^{\mathrm{sec}}},\\
\Xi_5^{(\kappa_o,\kappa_p,\xi_q^{(\kappa_o)})}
&=\left(\frac{\gamma_1\kappa_p}{\gamma_2\kappa_o+1}-\phi_H^{\mathrm{sec}}+1\right)
\frac{\gamma_5\xi_q^{(\kappa_o)}+1}{\phi_H^{\mathrm{sec}}\gamma_4}.\nonumber
\end{align}
The expression applies when $\gamma_7>\theta_H^{\mathrm{lat}}\gamma_8$; otherwise the joint success probability is zero. Increasing $O,P,Q$ controls the accuracy--complexity trade-off, with $\mathcal{O}(OPQ)$ summand evaluations.
\end{theorem}

\begin{proof}
See Appendix~\ref{app:proof}.
\end{proof}

\section{Numerical Results}\label{sec:numerical}

The analytical approximation is evaluated against Monte Carlo simulation. Unless varied, the geometry is $(x_H,y_H)=(60,20)$ m, $(x_L,y_L)=(30,-10)$ m, $(x_U,y_U)=(0,0)$ m, $(x_B,y_B,h_B)=(-40,0,10)$ m, and $(x_E,y_E)=(150,0)$ m. The study varies the UAV transmit SNR $\gamma_U\equiv\gamma_0=P_U/N_0$ over $[0,30]$ dBm, with common noise power $N_0=N_U=N_E=N_B$. The dimensionless propagation factors are $\kappa_{\mathrm{LoS}}=4.1867\times10^{-4}$ and $\kappa_{\mathrm{NLoS}}=8.3733\times10^{-3}$ (calibration constants, not tied to a carrier frequency). We use $\beta_i=0.85$, $f_B^{\mathrm{MEC}}=10^8$ Hz, $\mu=10$ cycles/bit, $\sigma=2$, $\upsilon=0.1581$, and $\nu=9.6177$.

Unless stated otherwise, $l=10^4$ bits, $\alpha=0.7$, $\rho=0.75$, $m_\Theta=2$, and $\Omega_\Theta=1$. The quadrature orders are $O=P=10$, $Q=10^3$; Monte Carlo curves use $2\times10^5$ trials per point with fixed random seeds. Each sweep reports the empirical maximizer on the simulated grid (the ``Optimal point'' in each figure); these are grid-search optima, not the solution of a formal optimization problem, and no claim of protocol-level optimality is made.

\subsection{Effect of Transmit SNR and Time Budget}
\begin{figure}[t]
\centering\includegraphics[width=.52\textwidth]{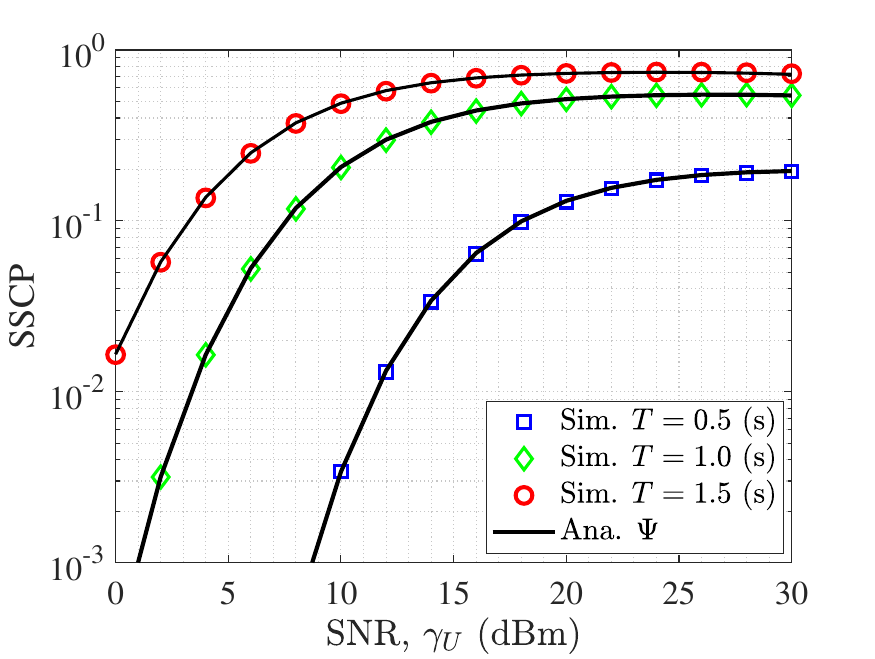}
\caption{SSCP versus transmit SNR for different time budgets $T_{\mathrm{blk}}$.}\label{fig:snr}
\end{figure}

Figure~\ref{fig:snr} shows close agreement between the finite-sum analysis and simulation, with UAV altitude fixed at $h_U=50$ m. A higher transmit SNR strengthens both backscatter reception and forwarding, and SSCP increases monotonically with $\gamma_U$ for every tested block duration; no interior optimum arises with respect to SNR. A larger $T_{\mathrm{blk}}$ also improves SSCP by relaxing the joint communication and computation constraints, shifting the curve upward and reducing the SNR needed to approach saturation.
Analytical and simulated curves agree closely over the tested ranges; the small residual gap is consistent with the independence approximation of Remark~\ref{rem:independence}.

\subsection{Effect of UAV Altitude and Bandwidth}
\begin{figure}[t]
\centering\includegraphics[width=.52\textwidth]{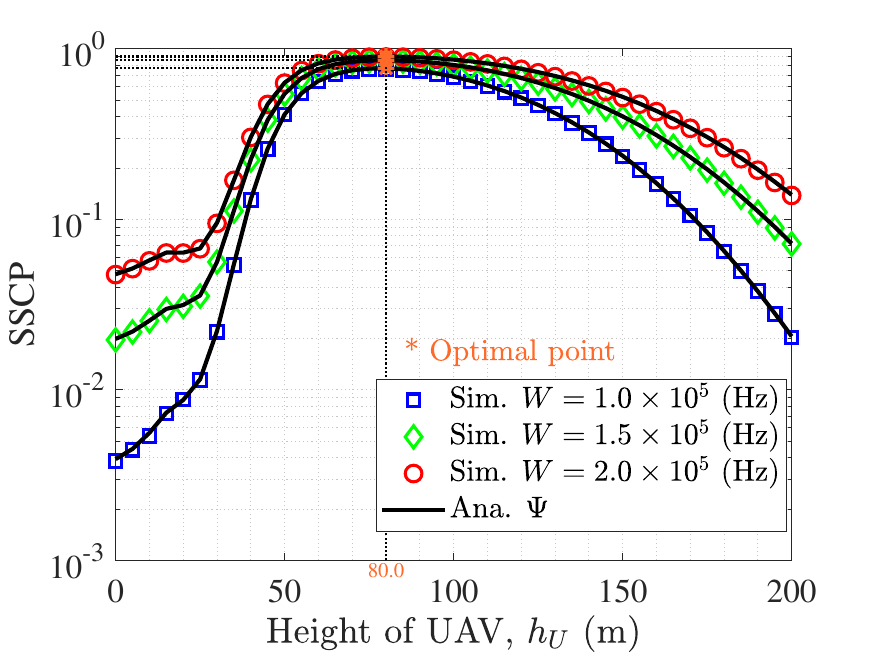}
\caption{SSCP versus UAV altitude for different system bandwidths.}\label{fig:height}
\end{figure}

Figure~\ref{fig:height} indicates an intermediate altitude balancing higher LoS probability against increasing propagation distance, with $\gamma_U=15$ dBm and $T_{\mathrm{blk}}=1$ s. Across bandwidths $W\in\{1.0,1.5,2.0\}\times10^5$ Hz, the optimal point is the same altitude, $h_U=80.0$ m, in every case; altitude trades off LoS probability against path length essentially independently of $W$. Increasing bandwidth improves SSCP at every altitude.

\subsection{Effect of UAV Horizontal Position}
\begin{figure}[t]
\centering\includegraphics[width=.55\textwidth]{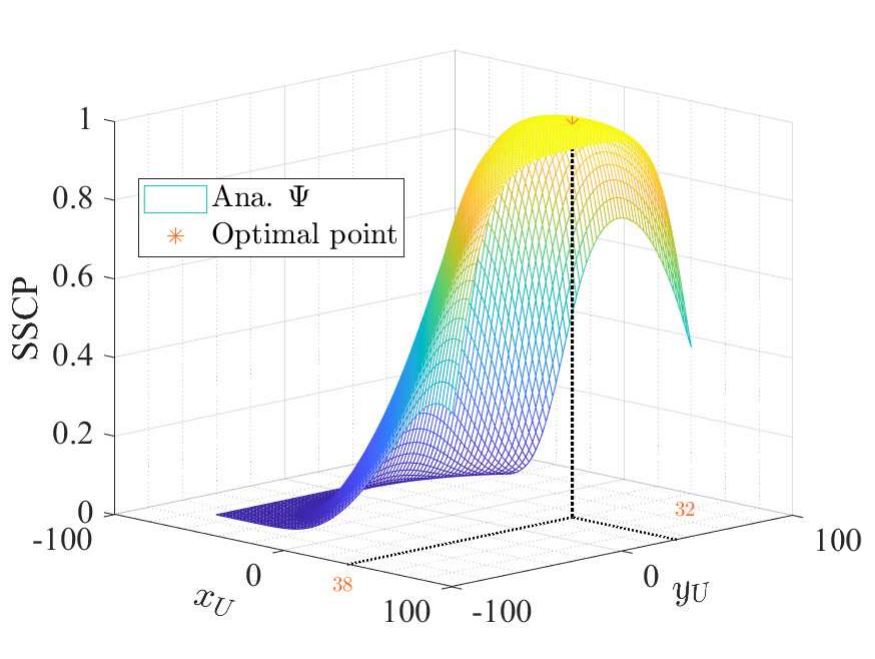}
\caption{SSCP versus UAV horizontal coordinates.}\label{fig:position}
\end{figure}

Figure~\ref{fig:position} shows SSCP versus UAV horizontal coordinates, with $h_U=50$ m, $\gamma_U=20$ dBm, and $T_{\mathrm{blk}}=1.5$ s, over $[-100,100]^2$ m. The optimal point is $(x_U,y_U)\approx(38,32)$ m, where $\Psi\to1$. The optimum sits closer to the two BEDs than to the base station, consistent with the backscatter links being the more power-limited hop.

\subsection{Effect of NOMA Power Allocation}\label{sec:rho}
\begin{figure}[t]
\centering\includegraphics[width=.52\textwidth]{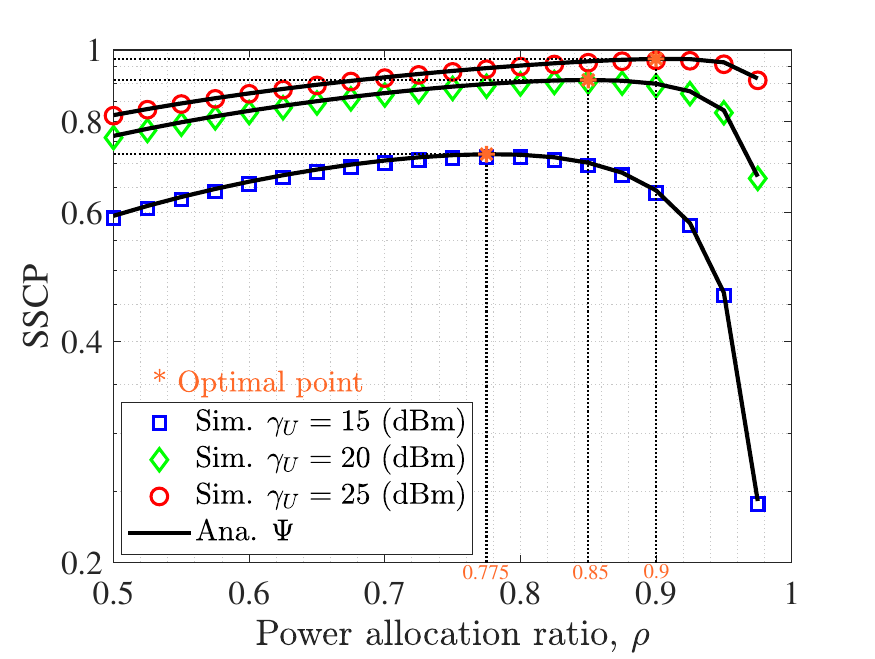}
\caption{SSCP versus NOMA power-allocation coefficient, with grid-search optimal points marked.}\label{fig:rho}
\end{figure}

Figure~\ref{fig:rho} shows SSCP versus the power-allocation coefficient $\rho$, with $h_U=50$ m, $T_{\mathrm{blk}}=1$ s, and $\gamma_U\in\{15,20,25\}$ dBm. Unlike the boundary-favoring behavior of an earlier, coarser sweep, the refined search identifies a genuine \emph{interior} optimum for every SNR: $\rho^\star\approx0.775$, $0.85$, $0.90$, with $\Psi^\star\approx0.73$, $0.93$, $0.98$, respectively. The optimum shifts toward larger $\rho$ as SNR increases, since a stronger link tolerates a more unequal split before $L$'s share becomes the bottleneck. Beyond it, SSCP falls sharply as $\rho\to1$, where $L$'s vanishing share collapses the joint SSCP -- confirming these are grid-search maximizers, not a solved optimization, and that near-equal power to $H$ is not favorable.

\subsection{Effect of Task-Partition Coefficient}\label{sec:alpha}
\begin{figure}[t]
\centering\includegraphics[width=.52\textwidth]{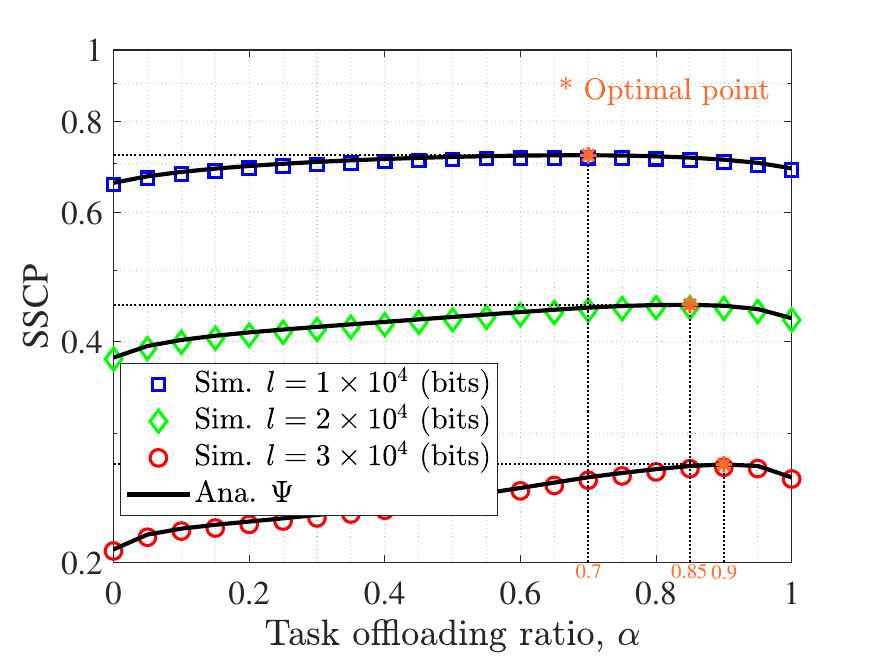}
\caption{SSCP versus task-partition coefficient for different aggregate workloads, with grid-search optimal points marked.}\label{fig:alpha}
\end{figure}

Figure~\ref{fig:alpha} shows SSCP versus the task-partition coefficient $\alpha$, with $h_U=50$ m, $\gamma_U=15$ dBm, $\rho=0.75$, and $T_{\mathrm{blk}}=1$ s, over $\alpha\in[0,1]$ and workloads $l\in\{1,2,3\}\times10^4$ bits. For every workload, SSCP now rises to an interior maximum rather than being monotone: $\alpha^\star\approx0.70$, $0.85$, $0.90$, with $\Psi^\star\approx0.72$, $0.45$, $0.33$, respectively. Too small an $\alpha$ starves $H$'s share of the deadline-and-secrecy event, while $\alpha$ near $1$ does the same to $L$; the interior optimum balances both devices' joint requirements under $\tau_{\mathrm{sys}}=\max\{\tau_H^{\mathrm{off}},\tau_L^{\mathrm{off}}\}$. Larger $l$ reduces SSCP throughout, and the optimal share shifts toward $H$ as $l$ grows, since $H$'s larger power share $\rho>0.5$ absorbs a heavier workload more efficiently. These results confirm the reviewer's expectation of an interior, rather than boundary-favoring, trade-off; a formal joint optimization over $(\alpha,\rho)$ is left for future work.

\section{Conclusion}\label{sec:conclusion}

This paper studied secure computation offloading in a UAV relay-aided BC-NOMA MEC network with a passive eavesdropper. It formulated SSCP using dimensionally consistent latency and securely delivered-bit events and derived a Gaussian--Chebyshev finite-sum approximation for product Nakagami-$m$ channels. Refined numerical results located, by grid search, interior operating points that jointly balance both BEDs' latency-secrecy requirements: $\rho^\star\approx0.775$--$0.90$ for the tested powers and $\alpha^\star\approx0.70$--$0.90$ for the tested workloads, both well away from the degenerate boundaries $\rho\to1$ and $\alpha\to\{0,1\}$ where one device's share collapses. These are grid-search optima, not the outcome of a formal optimization problem; comparisons against OMA/TDMA, active (non-backscatter) transmission, no-relay operation, the non-secure setup of \cite{nguyen2026bc}, and a range of eavesdropper locations beyond the fixed $(150,0)$ m used here, together with imperfect SIC/CSI, UAV propulsion energy, and constrained joint trajectory-resource-partition optimization, are left for future work.

\appendix
\section{Derivation of the SSCP Approximation}\label{app:proof}

Conditioning on $X_L$, $X_H$, and $Y_L$ and invoking the independence approximation of Sect.~\ref{sec:sscp}, the SSCP can be written as the nested integral
\begin{align}
\Psi={}&[1-F_Z(\Xi_1)]
\int_{\Xi_2}^{\infty}\int_{\Xi_3(x_L)}^{\infty}
\int_{0}^{\Xi_4(x_L)}
F_{Y_H}\!\left(\Xi_5(x_L,x_H,y_L)\right)\nonumber\\
&\hspace{22mm}\times f_{Y_L}(y_L)f_{X_H}(x_H)f_{X_L}(x_L)
\,dy_L\,dx_H\,dx_L.
\label{eq:integral}
\end{align}
The thresholds $\Xi_1,\ldots,\Xi_5$, given explicitly in \eqref{eq:limits}, are obtained by solving the latency and secrecy inequalities in \eqref{eq:sscp}. The inner finite interval is mapped to $[-1,1]$. For each semi-infinite integral, the substitution $v=e^{-x}$ maps the domain to $(0,1]$. Applying Gaussian--Chebyshev quadrature to the three transformed integrals, with nodes as in \eqref{eq:nodes}, yields \eqref{eq:theorem}. The expression is an approximation rather than an exact closed form because it depends on the finite quadrature orders $O$, $P$, and $Q$, in addition to the independence approximation.

\begin{credits}
	\subsubsection{\ackname}
	This research is funded by the FPT University under grant number DHFPT2026-22.
\end{credits}

\bibliographystyle{splncs04}
\bibliography{references}

\end{document}